\documentclass[conference]{IEEEtran}
\IEEEoverridecommandlockouts
\usepackage{amsmath,amssymb,amsfonts,amsthm}
\usepackage{graphicx}
\usepackage{algorithm}
\usepackage{algorithmic}
\usepackage{cite}
\usepackage{xcolor}
\usepackage{pgfplots}
\pgfplotsset{compat=1.16}

\newtheorem{lemma}{Lemma}
\newtheorem{proposition}{Proposition}

\newcommand{\diag}{\mathrm{diag}}
\newcommand{\SINR}{\mathrm{SINR}}
\newcommand{\SNR}{\mathrm{SNR}}

\begin{document}

\title{Uplink-Aware Target Detection in Swarm NCR-Assisted ISAC\thanks{The work by \"O. T. Demir was supported by the BAGEP Award of the Science Academy with funding supplied by \"Ozg\"ul ve Arma\u{g}an \c{C}a\u{g}layan Vakf\i. The authorS acknowledge the use of the AI assistants Claude (Anthropic) and ChatGPT (GPT-6.2, OpenAI) for checking the derivations, developing the simulation code, and improving the presentation of the paper.
}}

\author{\IEEEauthorblockN{\"Ozlem Tu\u{g}fe Demir\IEEEauthorrefmark{1} and Alva Kosasih\IEEEauthorrefmark{2}}
\IEEEauthorblockA{\IEEEauthorrefmark{1}Department of Electrical and Electronics Engineering, Bilkent University, Ankara, T\"urkiye, ozlemtugfedemir@bilkent.edu.tr}
\IEEEauthorblockA{\IEEEauthorrefmark{2}Nokia Technology, Espoo, Finland, alva.kosasih@nokia.com}}

\maketitle

\begin{abstract}
This paper considers an uplink integrated sensing and communication (ISAC) system, where a full-duplex base station (BS) transmits a probing signal to detect a passive target while it receives the data of multiple user equipments (UEs), and a swarm of network-controlled repeaters (NCRs) assists both functionalities. Since the NCRs observe the target from different angles, the target reflects the signal of each path with a different and unknown coefficient. We utilize the generalized likelihood ratio test (GLRT) detector, which does not require the statistics of the reflection coefficients. We then maximize the sensing signal-to-noise ratio (SNR), which is the sum of the strengths of the echo paths, subject to the uplink signal-to-interference-plus-noise ratio (SINR) requirements, and we propose an alternating optimization of the uplink powers and the illumination power, where the powers are updated by a fixed-point iteration and the sensing SNR improves monotonically. Numerical results show that the joint design increases the detection probability from 0.30 to 0.76 at a 10\,dB uplink SINR target compared to UEs that transmit with full power, and it achieves a higher detection probability with 8 probing symbols than a fixed beamformer with 16 symbols.
\end{abstract}

\begin{IEEEkeywords}
Integrated sensing and communication, network-controlled repeaters, target detection, uplink, GLRT.
\end{IEEEkeywords}

\section{Introduction}

Integrated sensing and communication (ISAC) is envisioned as a key feature of 6G networks, where the same spectrum, hardware and waveforms are utilized both for data transmission and for sensing the environment \cite{Liu2022}. Most ISAC studies consider a base station (BS) that illuminates the targets with its downlink signals. However, in practice, the uplink resources are equally occupied, and a full-duplex BS can transmit a probing signal while it receives the data of the user equipments (UEs) \cite{He2023}. Then, the uplink signals and the echo interfere with each other, which results in a communication--detection tradeoff.

Network-controlled repeaters (NCRs) have been standardized in 3GPP Release~18 as low-cost amplify-and-forward devices whose beams and on/off states are controlled by the BS \cite{Carvalho2026}. A swarm of repeaters can provide a performance similar to distributed multiple-input multiple-output (MIMO) systems at a much lower cost \cite{Willhammar2024,ozan}, provided that the interaction between the repeaters remains stable \cite{Bai2025}. Recently, the repeater gains are optimized for a full-duplex massive MIMO system with uplink and downlink UEs in \cite{Mohammadi2026}. Repeaters for sensing have received less attention. In \cite{Akesson2025}, a single NCR assists a downlink ISAC system, and its non-cancelable interference degrades the range estimation at the BS. In \cite{Chowdhury2025}, a dual-antenna repeater amplifies the target echo in a bistatic ISAC system and the detection probability of a generalized likelihood ratio test (GLRT) is analyzed. The opportunities and challenges of repeater swarms for ISAC are discussed in \cite{Osorio2026}.

The joint design of the probing beamformer and the uplink powers for target detection with an NCR swarm in the presence of uplink UEs has not been considered. In this setup, every NCR strengthens the illumination and the echo, but it also forwards the uplink interference and its own noise. Moreover, the NCRs observe the target from widely separated angles, and the reflection coefficients of different paths are different, as in MIMO radar with widely separated antennas \cite{Fishler2006,Haimovich2008}. In this paper, we model each combination of an incident and a scattered path by an independent reflection coefficient, and we maximize the sensing signal-to-noise ratio (SNR) subject to the uplink signal-to-interference-plus-noise ratio (SINR) requirements. The first novelty of this paper is this target model for NCR swarms, where the BS combines the $N+1$ echo paths by a GLRT detector that does not require the statistics of the reflection coefficients. Then, we show that the beamformer affects the uplink only through the illumination power, i.e., the total power that the BS delivers to the target through the direct path and the NCR-assisted paths, which also determines the interference that the echo causes to the uplink, and, by normalizing the uplink powers by the illumination power, we obtain an alternating optimization with fixed-point power updates, which monotonically increases the illumination power. To the best of the authors' knowledge, this paper is the first work that jointly designs the BS and the UEs for uplink-aware target detection with an NCR swarm.

\emph{Notation:} $(\cdot)^T$, $(\cdot)^*$ and $(\cdot)^H$ denote the transpose, conjugate and conjugate transpose, respectively. $\diag(\mathbf{x})$ is the diagonal matrix with the entries of $\mathbf{x}$ on its diagonal, $\mathcal{CN}(\mathbf{0},\mathbf{R})$ is the circularly symmetric complex Gaussian distribution, $\mathbf{A}\preceq\mathbf{B}$ means that $\mathbf{B}-\mathbf{A}$ is positive semidefinite and $\mathrm{tr}(\cdot)$ is the trace.

\section{System Model}\label{sec:system}

We consider an uplink ISAC system where a full-duplex BS with $M_t$ transmit and $M_r$ receive antennas serves $K$ single-antenna UEs and aims to detect the presence of a passive point target. The system is assisted by $N$ full-duplex amplify-and-forward NCRs. NCR $n$ multiplies its received signal by the amplification coefficient $\alpha_n\in\mathbb{C}$, which is configured by the BS, and we define $\boldsymbol{\alpha}=[\alpha_1,\ldots,\alpha_N]^T$ and $\mathbf{A}=\diag(\boldsymbol{\alpha})$. Each NCR provides at most the gain $|\alpha_n|\leq\alpha_{\max}$ and its output power is limited to $P_{\mathrm{R}}$. The model represents one subcarrier of an orthogonal frequency-division multiplexing (OFDM) system whose cyclic prefix is longer than the delays of all direct and NCR-assisted paths, and a quasi-static channel is considered.

The channels from the BS transmit array to the target and from the target to the BS receive array are $\mathbf{h}_{\mathrm{BT}}\in\mathbb{C}^{M_t}$ and $\mathbf{h}_{\mathrm{TB}}\in\mathbb{C}^{M_r}$, respectively. The channels from the BS to NCR $n$ and from NCR $n$ to the BS are $\mathbf{g}_n\in\mathbb{C}^{M_t}$ and $\mathbf{f}_n\in\mathbb{C}^{M_r}$, respectively, and $\mathbf{F}=[\mathbf{f}_1,\ldots,\mathbf{f}_N]$. The channels from NCR $n$ to the target and from the target to NCR $n$ are $c_n^t$ and $c_n^r$, respectively. The direct channel from UE $k$ to the BS is $\mathbf{d}_k\in\mathbb{C}^{M_r}$, the channel from UE $k$ to NCR $n$ is $h_{k,n}$ and $\mathbf{H}_k=\diag(h_{k,1},\ldots,h_{k,N})$. The BS knows these quasi-static channels.

In symbol time $l$, the BS transmits $\mathbf{w}s[l]$, where $\mathbf{w}$ is the sensing beamformer with $\|\mathbf{w}\|^2\leq P_{\mathrm{BS}}$ for the maximum BS transmit power $P_{\mathrm{BS}}$ and $s[l]$ is the known probing symbol with $|s[l]|=1$. UE $k$ transmits $\sqrt{p_k}x_k[l]$, where $p_k$ is its transmit power, with $x_k[l]\sim\mathcal{CN}(0,1)$ and $0\leq p_k\leq P_{\max}$ for the maximum UE transmit power $P_{\max}$, and $\mathbf{p}=[p_1,\ldots,p_K]^T$. The target echo experiences a two-way path loss and is negligible in the input power of NCR $n$, which is
\begin{equation}\label{eq:rho}
\rho_n(\mathbf{w},\mathbf{p}) = |\mathbf{g}_n^H\mathbf{w}|^2 + \sum_{k=1}^K p_k|h_{k,n}|^2 + \sigma_r^2,
\end{equation}
where $\sigma_r^2$ is the NCR noise power. Hence, the output power constraint is $|\alpha_n|^2\rho_n(\mathbf{w},\mathbf{p})\leq P_{\mathrm{R}}$. The weak NCR-to-NCR links are neglected.

\subsection{Target Reflection Model}

The target is illuminated through $N+1$ incident paths. The complex amplitude of the direct path is $\iota_0=\mathbf{h}_{\mathrm{BT}}^H\mathbf{w}$ and that of the path through NCR $n$ is $\iota_n=\alpha_nc_n^t\mathbf{g}_n^H\mathbf{w}$. Similarly, the echo reaches the BS through $N+1$ scattered paths with the effective channels $\mathbf{b}_0=\mathbf{h}_{\mathrm{TB}}$ and $\mathbf{b}_n=\alpha_nc_n^r\mathbf{f}_n$, and we define $\mathbf{B}=[\mathbf{b}_0,\ldots,\mathbf{b}_N]\in\mathbb{C}^{M_r\times(N+1)}$. The signal that arrives through incident path $i$ is reflected into scattered path $j$ with the coefficient $\beta_{i,j}$. In this paper, we assume that the coefficients $\beta_{i,j}\sim\mathcal{CN}(0,\sigma_\beta^2)$ are independent for all $(i,j)$, i.e., we neglect the correlation between the reflections of different paths. The coefficients are unknown and constant over the $L$ symbols of the sensing interval (i.e., Swerling-I model). Then, the echo that the BS receives through scattered path $j$ is $\gamma_j s[l]$ with $\gamma_j=\sum_{i=0}^N\beta_{i,j}\iota_i$. The coefficients $\gamma_0,\ldots,\gamma_N$ are independent and $\gamma_j\sim\mathcal{CN}(0,\sigma_\beta^2t)$, where
\begin{equation}\label{eq:t}
t = \sum_{i=0}^N|\iota_i|^2 = \mathbf{w}^H\mathbf{U}\mathbf{w}, \quad \mathbf{U} = \mathbf{h}_{\mathrm{BT}}\mathbf{h}_{\mathrm{BT}}^H + \sum_{n=1}^N|\alpha_nc_n^t|^2\mathbf{g}_n\mathbf{g}_n^H
\end{equation}
is the illumination power.

The effective uplink channel of UE $k$ is $\mathbf{e}_k=\mathbf{d}_k+\mathbf{F}\mathbf{H}_k\boldsymbol{\alpha}$. The BS self-interference and the probing signal returned through the BS--NCR--BS paths are deterministic and known at the BS, and they are cancelled. Hence, with $\boldsymbol{\gamma}=[\gamma_0,\ldots,\gamma_N]^T$, the received signal at the BS is
\begin{equation}\label{eq:y}
\mathbf{y}[l] = \mathbf{B}\boldsymbol{\gamma}s[l] + \sum_{k=1}^K\sqrt{p_k}\,\mathbf{e}_kx_k[l] + \mathbf{F}\mathbf{A}\mathbf{z}[l] + \mathbf{n}[l],
\end{equation}
where $\mathbf{z}[l]\sim\mathcal{CN}(\mathbf{0},\sigma_r^2\mathbf{I}_N)$ is the NCR noise and $\mathbf{n}[l]\sim\mathcal{CN}(\mathbf{0},\sigma^2\mathbf{I}_{M_r})$ is the BS noise.

\section{Detection and Problem Formulation}\label{sec:metrics}

In this section, we first describe the GLRT detector at the BS and define the sensing SNR, which we use as the design metric. Then, we formulate the joint design of the sensing beamformer and the uplink powers that maximizes the sensing SNR subject to the uplink SINR requirements.

\subsection{GLRT Detector}

The BS applies the matched filter $\bar{\mathbf{y}}=\frac{1}{\sqrt{L}}\sum_{l=1}^L s^*[l]\mathbf{y}[l]=\sqrt{L}\mathbf{B}\boldsymbol{\gamma}+\bar{\mathbf{n}}$, where the data and noise are independent over time and, hence, $\bar{\mathbf{n}}\sim\mathcal{CN}(\mathbf{0},\mathbf{R})$ with
\begin{equation}\label{eq:R}
\mathbf{R}(\mathbf{p}) = \sum_{k=1}^K p_k\mathbf{e}_k\mathbf{e}_k^H + \sigma_r^2\mathbf{F}\mathbf{A}\mathbf{A}^H\mathbf{F}^H + \sigma^2\mathbf{I}_{M_r}.
\end{equation}
The binary hypothesis test for target detection is
\begin{align}
\mathcal{H}_0&: \ \bar{\mathbf{y}} = \bar{\mathbf{n}}, \nonumber\\
\mathcal{H}_1&: \ \bar{\mathbf{y}} = \sqrt{L}\mathbf{B}\boldsymbol{\gamma}+\bar{\mathbf{n}}, \label{eq:hyp}
\end{align}
where the hypotheses represent the absence and presence of the target, respectively. The illumination power $t$ is known at the BS since it depends only on $\mathbf{w}$ and the channels. However, $\sigma_\beta^2$ depends on the radar cross section of the target, which is not known in practice. Hence, the BS treats $\boldsymbol{\gamma}$ as an unknown deterministic vector and uses the GLRT detector \cite{Kay1998}, which decides $\mathcal{H}_1$ if
\begin{equation}
\frac{\max_{\boldsymbol{\gamma}}f(\bar{\mathbf{y}};\boldsymbol{\gamma},\mathcal{H}_1)}{f(\bar{\mathbf{y}};\mathcal{H}_0)} > \eta',
\end{equation}
where $f(\cdot)$ denotes the probability density function under the respective hypothesis and $\eta'$ is a threshold. Since $\bar{\mathbf{y}}\sim\mathcal{CN}(\sqrt{L}\mathbf{B}\boldsymbol{\gamma},\mathbf{R})$ under $\mathcal{H}_1$ and $\bar{\mathbf{y}}\sim\mathcal{CN}(\mathbf{0},\mathbf{R})$ under $\mathcal{H}_0$, the two density functions have the same factor $1/(\pi^{M_r}\det(\mathbf{R}))$, and the logarithm of their ratio for a given $\boldsymbol{\gamma}$ is
\begin{align}
&\ln\frac{f(\bar{\mathbf{y}};\boldsymbol{\gamma},\mathcal{H}_1)}{f(\bar{\mathbf{y}};\mathcal{H}_0)} \nonumber\\
&= \bar{\mathbf{y}}^H\mathbf{R}^{-1}\bar{\mathbf{y}} - \big(\bar{\mathbf{y}}-\sqrt{L}\mathbf{B}\boldsymbol{\gamma}\big)^H\mathbf{R}^{-1}\big(\bar{\mathbf{y}}-\sqrt{L}\mathbf{B}\boldsymbol{\gamma}\big). \label{eq:llr}
\end{align}
Hence, the maximization in the numerator is equivalent to the weighted least-squares problem
\begin{equation}\label{eq:wls}
\underset{\boldsymbol{\gamma}}{\textrm{minimize}} \quad \big(\bar{\mathbf{y}}-\sqrt{L}\mathbf{B}\boldsymbol{\gamma}\big)^H\mathbf{R}^{-1}\big(\bar{\mathbf{y}}-\sqrt{L}\mathbf{B}\boldsymbol{\gamma}\big).
\end{equation}
By setting the gradient with respect to $\boldsymbol{\gamma}^*$ to zero, we obtain $\mathbf{B}^H\mathbf{R}^{-1}(\bar{\mathbf{y}}-\sqrt{L}\mathbf{B}\hat{\boldsymbol{\gamma}})=\mathbf{0}$, and, when $\mathbf{B}$ has full column rank, the solution is
\begin{equation}\label{eq:gamma_hat}
\hat{\boldsymbol{\gamma}} = \frac{1}{\sqrt{L}}\mathbf{G}^{-1}\mathbf{B}^H\mathbf{R}^{-1}\bar{\mathbf{y}}, \quad \mathbf{G}=\mathbf{B}^H\mathbf{R}^{-1}\mathbf{B}.
\end{equation}
Then, the residual is $\bar{\mathbf{y}}-\sqrt{L}\mathbf{B}\hat{\boldsymbol{\gamma}}=\mathbf{P}\bar{\mathbf{y}}$ with $\mathbf{P}=\mathbf{I}_{M_r}-\mathbf{B}\mathbf{G}^{-1}\mathbf{B}^H\mathbf{R}^{-1}$, and a direct multiplication gives $\mathbf{P}^H\mathbf{R}^{-1}\mathbf{P}=\mathbf{R}^{-1}-\mathbf{R}^{-1}\mathbf{B}\mathbf{G}^{-1}\mathbf{B}^H\mathbf{R}^{-1}$. By inserting $\hat{\boldsymbol{\gamma}}$ into \eqref{eq:llr}, the term $\bar{\mathbf{y}}^H\mathbf{R}^{-1}\bar{\mathbf{y}}$ cancels, and the GLRT detector becomes \cite{Kay1998}
\begin{equation}\label{eq:glrt}
T = \bar{\mathbf{y}}^H\mathbf{R}^{-1}\mathbf{B}\left(\mathbf{B}^H\mathbf{R}^{-1}\mathbf{B}\right)^{-1}\mathbf{B}^H\mathbf{R}^{-1}\bar{\mathbf{y}} \ \gtrless_{\mathcal{H}_0}^{\mathcal{H}_1}\ \eta,
\end{equation}
where the threshold $\eta=\ln\eta'$ is selected to satisfy a given false alarm probability $P_{\mathrm{FA}}$. The detection probability $P_{\mathrm{D}}=\Pr(T>\eta\,|\,\mathcal{H}_1)$ can be computed by Monte Carlo trials.

The detection performance improves with the strengths of the $N+1$ echo paths. As the design metric, we use the sensing SNR
\begin{align}
\SNR_s(t,\mathbf{p}) &= L\sigma_\beta^2\,t\sum_{j=0}^N\mathbf{b}_j^H\mathbf{R}(\mathbf{p})^{-1}\mathbf{b}_j \nonumber\\
&= L\sigma_\beta^2\,t\,\mathrm{tr}\big(\mathbf{B}^H\mathbf{R}(\mathbf{p})^{-1}\mathbf{B}\big), \label{eq:snr}
\end{align}
which is the sum of the SNRs of the echo paths after suppressing the uplink interference and the NCR noise. The sensing SNR is the product of the illumination power $t$, which depends on $\mathbf{w}$, and the sum of the array gains of the echo paths, which depends on $\mathbf{p}$. Since $L\sigma_\beta^2$ is a constant, maximizing $\SNR_s$ is equivalent to maximizing $t\,\mathrm{tr}(\mathbf{B}^H\mathbf{R}(\mathbf{p})^{-1}\mathbf{B})$, which does not depend on $\sigma_\beta^2$.

\subsection{Problem Formulation}

The BS decodes each UE by treating the other UEs, the echo, and the NCR noise as interference. With the minimum mean-squared error (MMSE) combiner, the SINR of UE $k$ is
\begin{align}
\SINR_k &= p_k\mathbf{e}_k^H\boldsymbol{\Psi}_k^{-1}\mathbf{e}_k, \label{eq:SINR}\\
\boldsymbol{\Psi}_k &= \sum_{i\neq k}p_i\mathbf{e}_i\mathbf{e}_i^H + \sigma_\beta^2t\,\mathbf{B}\mathbf{B}^H + \sigma_r^2\mathbf{F}\mathbf{A}\mathbf{A}^H\mathbf{F}^H + \sigma^2\mathbf{I}_{M_r}, \nonumber
\end{align}
where $\sigma_\beta^2t\mathbf{B}\mathbf{B}^H$ is the covariance matrix of the echo. In the SINR constraints, we use a nominal value of $\sigma_\beta^2$, which can be selected as an upper bound on the radar cross section to guarantee the uplink requirements. We note that $\mathbf{w}$ affects the uplink only through the illumination power $t$, while $\mathbf{p}$ affects the detection only through $\mathbf{R}$.

We fix the NCR coefficients with $\arg(\alpha_n)=0$ and the largest gains that satisfy the NCR power constraints when the BS transmits with full power toward $\mathbf{h}_{\mathrm{BT}}$ and all UEs transmit with $P_{\max}$, i.e., $|\alpha_n|=\min(\alpha_{\max},\sqrt{P_{\mathrm{R}}/\rho_n(\mathbf{w}_0,P_{\max}\mathbf{1})})$ with $\mathbf{w}_0=\sqrt{P_{\mathrm{BS}}}\mathbf{h}_{\mathrm{BT}}/\|\mathbf{h}_{\mathrm{BT}}\|$. We maximize the sensing SNR subject to the SINR requirements $\gamma_k$:
\begin{subequations}\label{eq:P1}
\begin{align}
\underset{\mathbf{w},\mathbf{p}}{\textrm{maximize}} \quad & \mathbf{w}^H\mathbf{U}\mathbf{w}\,\mathrm{tr}\big(\mathbf{B}^H\mathbf{R}(\mathbf{p})^{-1}\mathbf{B}\big) \\
\textrm{subject to} \quad & \SINR_k(\mathbf{w},\mathbf{p})\geq\gamma_k, \quad \forall k, \label{eq:P1_sinr}\\
& \|\mathbf{w}\|^2\leq P_{\mathrm{BS}}, \quad 0\leq p_k\leq P_{\max}, \quad \forall k, \label{eq:P1_bs}\\
& |\alpha_n|^2\rho_n(\mathbf{w},\mathbf{p})\leq P_{\mathrm{R}}, \quad \forall n. \label{eq:P1_ncr}
\end{align}
\end{subequations}
Problem \eqref{eq:P1} is non-convex since $\mathbf{w}$ and $\mathbf{p}$ are coupled.

\section{Proposed Alternating Optimization}\label{sec:wp}

Problem \eqref{eq:P1} is non-convex, and $\mathbf{w}$ and $\mathbf{p}$ cannot be updated alternately, since the smallest powers that satisfy the SINR constraints for a given $t$ meet all SINR targets with equality and, hence, the beamformer cannot increase $t$ for fixed powers. To obtain a structure that allows alternating updates, we normalize the variables by the illumination power and define $\mathbf{q}=\mathbf{p}/t$, $s=1/t$ and $\bar{\mathbf{w}}=\mathbf{w}/\sqrt{t}$, which gives $\bar{\mathbf{w}}^H\mathbf{U}\bar{\mathbf{w}}=1$. By writing $\mathbf{R}(\mathbf{p})=\sum_kp_k\mathbf{e}_k\mathbf{e}_k^H+\boldsymbol{\Omega}$ with $\boldsymbol{\Omega}=\sigma_r^2\mathbf{F}\mathbf{A}\mathbf{A}^H\mathbf{F}^H+\sigma^2\mathbf{I}_{M_r}$, the SINR in \eqref{eq:SINR} becomes
\begin{align}
\SINR_k(\mathbf{q},s) &= q_k\mathbf{e}_k^H\boldsymbol{\Phi}_k^{-1}\mathbf{e}_k, \label{eq:sinr_q}\\
\boldsymbol{\Phi}_k &= \sum_{i\neq k}q_i\mathbf{e}_i\mathbf{e}_i^H + \sigma_\beta^2\mathbf{B}\mathbf{B}^H + s\boldsymbol{\Omega}, \nonumber
\end{align}
and the objective of \eqref{eq:P1} becomes $t\,\mathrm{tr}(\mathbf{B}^H\mathbf{R}(\mathbf{p})^{-1}\mathbf{B})=f(\mathbf{q},s)$. Similarly, the power constraints become $q_k\leq sP_{\max}$, $\|\bar{\mathbf{w}}\|^2\leq sP_{\mathrm{BS}}$ and $|\mathbf{g}_n^H\bar{\mathbf{w}}|^2+\sum_kq_k|h_{k,n}|^2\leq sc_n$ with $c_n=P_{\mathrm{R}}/|\alpha_n|^2-\sigma_r^2$. Hence, \eqref{eq:P1} is equivalent to
\begin{subequations}\label{eq:P2}
\begin{align}
\underset{\mathbf{q},s,\bar{\mathbf{w}}}{\textrm{maximize}} \quad & f(\mathbf{q},s) = \mathrm{tr}\Big(\mathbf{B}^H\Big(\sum_{k=1}^Kq_k\mathbf{e}_k\mathbf{e}_k^H+s\boldsymbol{\Omega}\Big)^{-1}\mathbf{B}\Big) \\
\textrm{subject to} \quad & \SINR_k(\mathbf{q},s)\geq\gamma_k, \quad q_k\leq sP_{\max}, \quad \forall k, \label{eq:P2_ue}\\
& \bar{\mathbf{w}}^H\mathbf{U}\bar{\mathbf{w}}\geq1, \quad \|\bar{\mathbf{w}}\|^2\leq sP_{\mathrm{BS}}, \label{eq:P2_bs}\\
& |\mathbf{g}_n^H\bar{\mathbf{w}}|^2+\sum_{k=1}^Kq_k|h_{k,n}|^2\leq sc_n, \quad \forall n, \label{eq:P2_ncr}
\end{align}
\end{subequations}
where the illumination constraint is relaxed to an inequality since $\bar{\mathbf{w}}$ with $\bar{\mathbf{w}}^H\mathbf{U}\bar{\mathbf{w}}>1$ can be scaled down without violating the other constraints. The objective $f(\mathbf{q},s)$ is non-increasing in every $q_k$ and in $s$, and $\SINR_k(\mathbf{q},s)$ is non-increasing in $s$ since the noise term $s\boldsymbol{\Omega}$ increases with $s$. Hence, $\mathbf{q}$ and $s$ should be as small as possible, and decreasing $s$ never violates the SINR constraints. This allows the following alternating optimization (AO).

\emph{$\mathbf{q}$-update:} For fixed $s$, the smallest $\mathbf{q}$ that satisfies the SINR constraints is the fixed point $\mathbf{q}^\star(s)$ of $q_k\leftarrow J_k(\mathbf{q},s)=\gamma_k/(\mathbf{e}_k^H\boldsymbol{\Phi}_k^{-1}\mathbf{e}_k)$, $\forall k$, as shown in Lemma~\ref{lemma:q} below. Since smaller $\mathbf{q}$ also relaxes $q_k\leq sP_{\max}$ and \eqref{eq:P2_ncr}, this update keeps the current point feasible and does not decrease $f$.

\emph{$s$-update:} For fixed $\mathbf{q}$, we minimize $s$ over $(s,\bar{\mathbf{w}})$ subject to $q_k\leq sP_{\max}$, \eqref{eq:P2_bs} and \eqref{eq:P2_ncr}. The only non-convex constraint is $\bar{\mathbf{w}}^H\mathbf{U}\bar{\mathbf{w}}\geq1$, which we replace by its linear lower bound around the current beamformer $\bar{\mathbf{w}}_{(i)}$:
\begin{equation}\label{eq:ccp}
2\mathrm{Re}\{\bar{\mathbf{w}}_{(i)}^H\mathbf{U}\bar{\mathbf{w}}\}-\bar{\mathbf{w}}_{(i)}^H\mathbf{U}\bar{\mathbf{w}}_{(i)}\geq1.
\end{equation}
The resulting problem is a second-order cone program (SOCP). Since \eqref{eq:ccp} implies $\bar{\mathbf{w}}^H\mathbf{U}\bar{\mathbf{w}}\geq1$ and is satisfied by $\bar{\mathbf{w}}_{(i)}$, the update gives a feasible point with a non-increasing $s$, and the SINR constraints remain satisfied.

\begin{lemma}\label{lemma:q}
For $s>0$, $\mathbf{J}(\mathbf{q},s)=[J_1(\mathbf{q},s),\ldots,J_K(\mathbf{q},s)]^T$ is a standard interference function of $\mathbf{q}$. Hence, if the SINR constraints are feasible, the fixed point $\mathbf{q}^\star(s)$ is unique, the iteration converges to it from any starting point and $\mathbf{q}^\star(s)\leq\mathbf{q}$ (entrywise) for every $\mathbf{q}$ that satisfies the SINR constraints. Moreover, $\mathbf{q}^\star(s)$ is non-decreasing in $s$.
\end{lemma}
\begin{IEEEproof}
$J_k$ is positive since $\boldsymbol{\Phi}_k\succ\mathbf{0}$. It is monotonic in $\mathbf{q}$ since $\boldsymbol{\Phi}_k$ increases in the Loewner order when any $q_i$ increases, which decreases $\mathbf{e}_k^H\boldsymbol{\Phi}_k^{-1}\mathbf{e}_k$. It is scalable, i.e., $J_k(a\mathbf{q},s)<aJ_k(\mathbf{q},s)$ for $a>1$, since the echo and noise terms in $\boldsymbol{\Phi}_k$ are not scaled. Hence, $\mathbf{J}$ is a standard interference function \cite{Yates1995}, which gives the first part. Since $\boldsymbol{\Phi}_k$ is non-decreasing in $s$, $J_k(\mathbf{q},s)\leq J_k(\mathbf{q},s')$ for $s\leq s'$. Hence, $\mathbf{q}^\star(s')$ satisfies the SINR constraints for $s$, and the minimality of $\mathbf{q}^\star(s)$ gives $\mathbf{q}^\star(s)\leq\mathbf{q}^\star(s')$.
\end{IEEEproof}

\begin{proposition}\label{prop:wp}
The AO generates non-increasing sequences of $s$ and $\mathbf{q}$ and a non-decreasing objective, and, hence, it converges.
\end{proposition}
\begin{IEEEproof}
The $s$-update does not increase $s$. Then, the $\mathbf{q}$-update replaces $\mathbf{q}$ by $\mathbf{q}^\star(s)$, which is not larger than the previous $\mathbf{q}$ by Lemma~\ref{lemma:q}, since the previous $\mathbf{q}$ satisfies the SINR constraints also for the new (smaller) $s$. Since $f$ is non-increasing in $\mathbf{q}$ and $s$, the objective is non-decreasing. It is also bounded, since $\bar{\mathbf{w}}^H\mathbf{U}\bar{\mathbf{w}}\geq1$ and $\|\bar{\mathbf{w}}\|^2\leq sP_{\mathrm{BS}}$ give $s\geq1/(\lambda_{\max}(\mathbf{U})P_{\mathrm{BS}})$ and, hence, $f(\mathbf{q},s)\leq\lambda_{\max}(\mathbf{U})P_{\mathrm{BS}}\,\mathrm{tr}(\mathbf{B}^H\boldsymbol{\Omega}^{-1}\mathbf{B})$. Therefore, the objective converges.
\end{IEEEproof}

The proposed AO is summarized in Algorithm~\ref{alg:ao}. Since a smaller $s$ means a larger illumination power, the AO increases the illumination power in every iteration as long as the uplink and the NCRs can support it. Each iteration requires one fixed-point iteration and one SOCP.

\begin{algorithm}[t]
\caption{Proposed AO}\label{alg:ao}
\begin{algorithmic}[1]
\STATE \textbf{Initialize:} a small illumination power $t$, $s=1/t$, $\mathbf{q}=\mathbf{q}^\star(s)$ and $\bar{\mathbf{w}}=\mathbf{u}_1/\sqrt{\lambda_{\max}(\mathbf{U})}$, where $\mathbf{u}_1$ is the dominant eigenvector of $\mathbf{U}$.
\REPEAT
\STATE \textbf{$s$-update:} Update $(s,\bar{\mathbf{w}})$ by minimizing $s$ subject to $q_k\leq sP_{\max}$, $\|\bar{\mathbf{w}}\|^2\leq sP_{\mathrm{BS}}$, \eqref{eq:P2_ncr} and \eqref{eq:ccp} around the current $\bar{\mathbf{w}}$ (SOCP).
\STATE \textbf{$\mathbf{q}$-update:} Compute $\mathbf{q}^\star(s)$ by iterating $q_k\leftarrow J_k(\mathbf{q},s)$, $\forall k$.
\UNTIL{the relative decrease of $s$ is below a threshold}
\STATE \textbf{Output:} $\mathbf{p}=\mathbf{q}/s$ and $\mathbf{w}=\bar{\mathbf{w}}/\sqrt{s}$.
\end{algorithmic}
\end{algorithm}

\section{Numerical Results}\label{sec:results}

\begin{figure}[t]
\centering
\includegraphics[width=0.75\columnwidth, trim=24 0 73 25, clip]{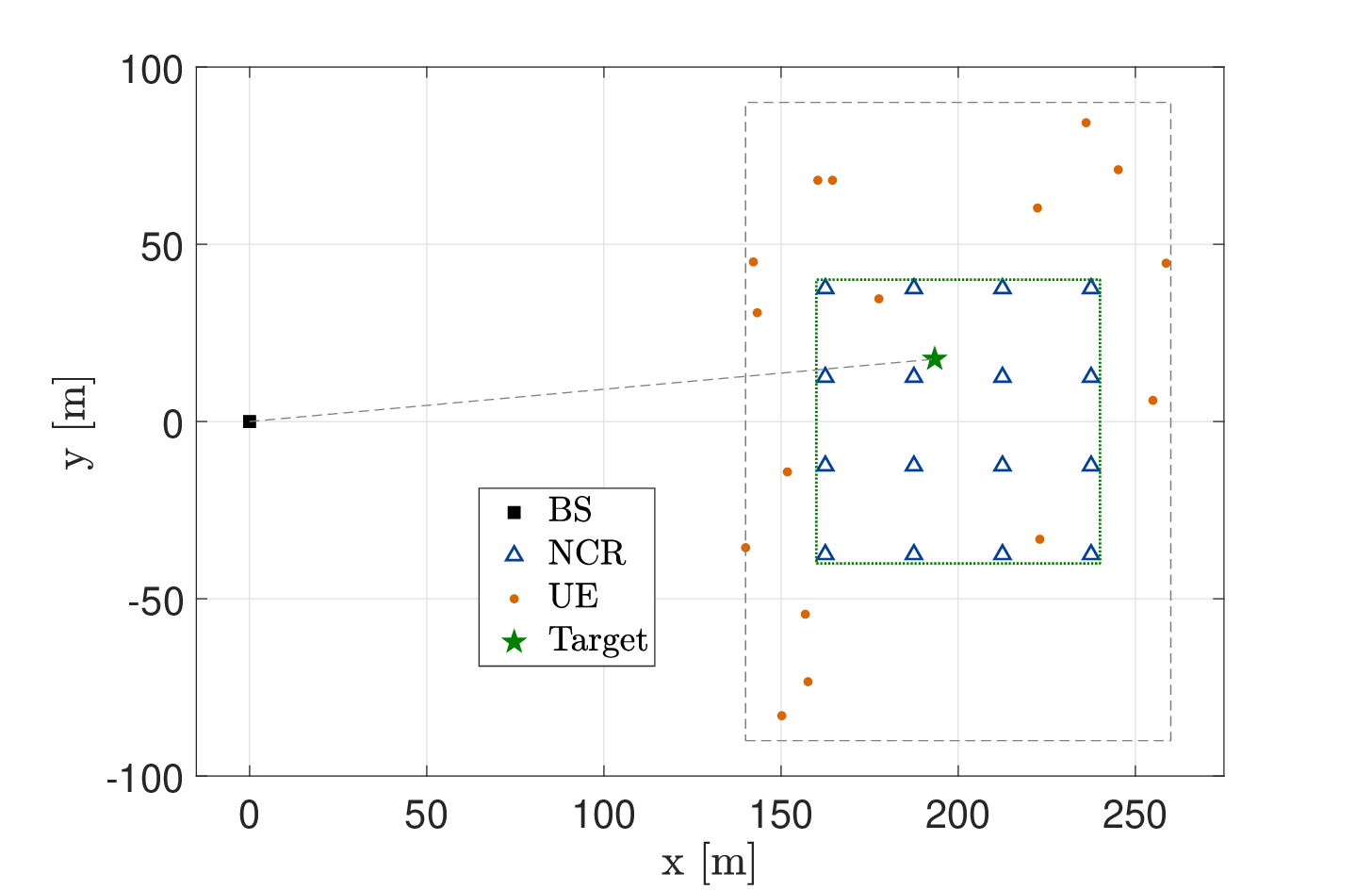}
\caption{Network layout (top view) with one realization of the target and UE locations. The target and the UEs are located in the dotted and dashed rectangles, respectively.}
\label{fig:layout}
\end{figure}

In this section, we evaluate the proposed design in the setup shown in Fig.~\ref{fig:layout}. The BS is at the origin at a height of $25$\,m with $M_t=M_r=64$ antennas in uniform linear arrays. $N=16$ NCRs at a height of $10$\,m are placed on a $4\times4$ grid with a spacing of $25$\,m centered at $(200,0)$\,m. In each realization, the target at a height of $1.5$\,m is uniformly located in $[160,240]\times[-40,40]$\,m with a distance of at least $5$\,m to all NCRs, and $K=16$ UEs at a height of $1.5$\,m are uniformly distributed in $[140,260]\times[-90,90]$\,m with a distance of at least $10$\,m to the NCRs and the target. The direct BS--target path is blocked with an additional loss of $15$\,dB. The BS--target, BS--NCR and NCR--target links follow the free-space path loss, while the UE--BS and UE--NCR links follow the 3GPP urban microcell non-line-of-sight and line-of-sight models \cite{3GPP38901}, respectively, where the UE--NCR links have Rician fading with factor $3$. The carrier frequency is $3.5$\,GHz, the bandwidth is $20$\,MHz and the noise figure is $7$\,dB. We set $P_{\mathrm{BS}}=40$\,dBm, $P_{\max}=P_{\mathrm{R}}=23$\,dBm, $\alpha_{\max}^2=80$\,dB, a radar cross section of $0$\,dBsm, $P_{\mathrm{FA}}=10^{-3}$ and $\gamma_k=\gamma$, $\forall k$. The results are averaged over 25 realizations of the target and UE locations and the channels, and the infeasible realizations are counted as $P_{\mathrm{D}}=0$. The detection probability is computed by Monte Carlo trials with $10^5$ realizations, and we have verified that the false alarm probability is $10^{-3}$.

We compare the following schemes with the same NCR coefficients. \emph{Opt.\ $\mathbf{w}$ + opt.\ $\mathbf{p}$:} the proposed design. \emph{Fixed $\mathbf{w}$ + opt.\ $\mathbf{p}$:} the beamformer direction is fixed to $\mathbf{h}_{\mathrm{BT}}/\|\mathbf{h}_{\mathrm{BT}}\|$, and its power and $\mathbf{p}$ are optimized by the AO, where the $s$-update is in closed form. \emph{Opt.\ $\mathbf{w}$ + fixed $\mathbf{p}$:} all UEs transmit with $P_{\max}$, and the BS uses the largest $t$ that satisfies the SINR, BS and NCR power constraints. \emph{Fixed $\mathbf{w}$ + fixed $\mathbf{p}$:} the same with the fixed beamformer direction. \emph{No NCR:} $\boldsymbol{\alpha}=\mathbf{0}$ with the proposed design.

\begin{figure}[t]
\centering
\includegraphics[width=0.85\columnwidth, trim=28 0 54 31, clip]{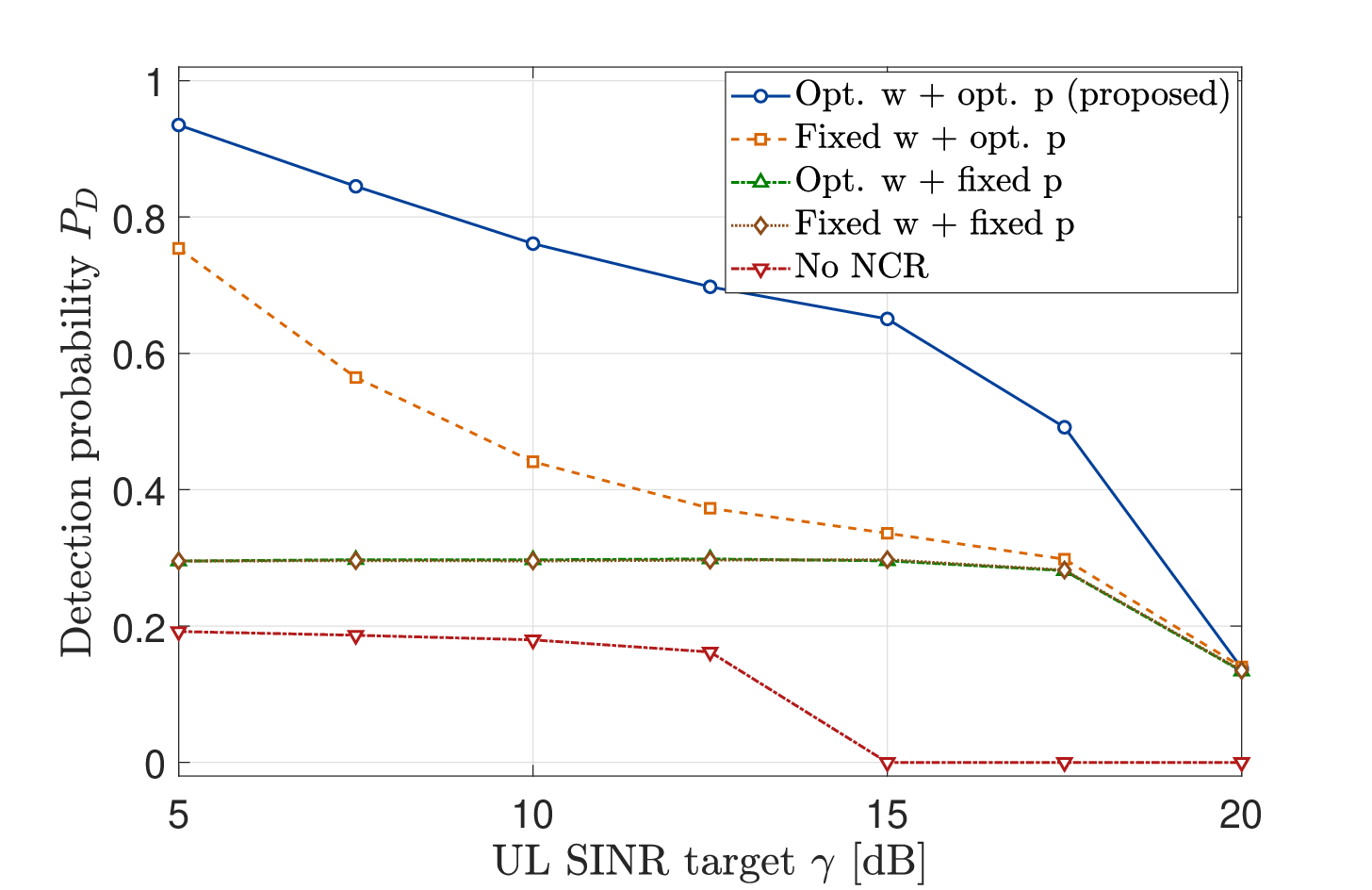}
\caption{Average detection probability of the ablation schemes versus the uplink SINR target for $L=16$.}
\label{fig:pd}
\end{figure}

In Fig.~\ref{fig:pd}, we plot the average detection probability versus the uplink SINR target $\gamma$ for $L=16$ probing symbols. At $\gamma=10$\,dB, the proposed design achieves $P_{\mathrm{D}}=0.76$, while the fixed beamformer and the fixed power schemes achieve $0.44$ and $0.30$, respectively. Without NCRs, $P_{\mathrm{D}}$ is $0.18$ since only the blocked direct path is available. The largest gain comes from the power control. The two fixed power schemes coincide, but the beamformer optimization brings a large gain when the powers are optimized. At $\gamma=20$\,dB, the uplink requirements limit the illumination power of all schemes, and $P_{\mathrm{D}}$ reduces to approximately $0.13$ for all schemes with NCRs.

\begin{figure}[t]
\centering
\includegraphics[width=0.85\columnwidth, trim=28 0 54 31, clip]{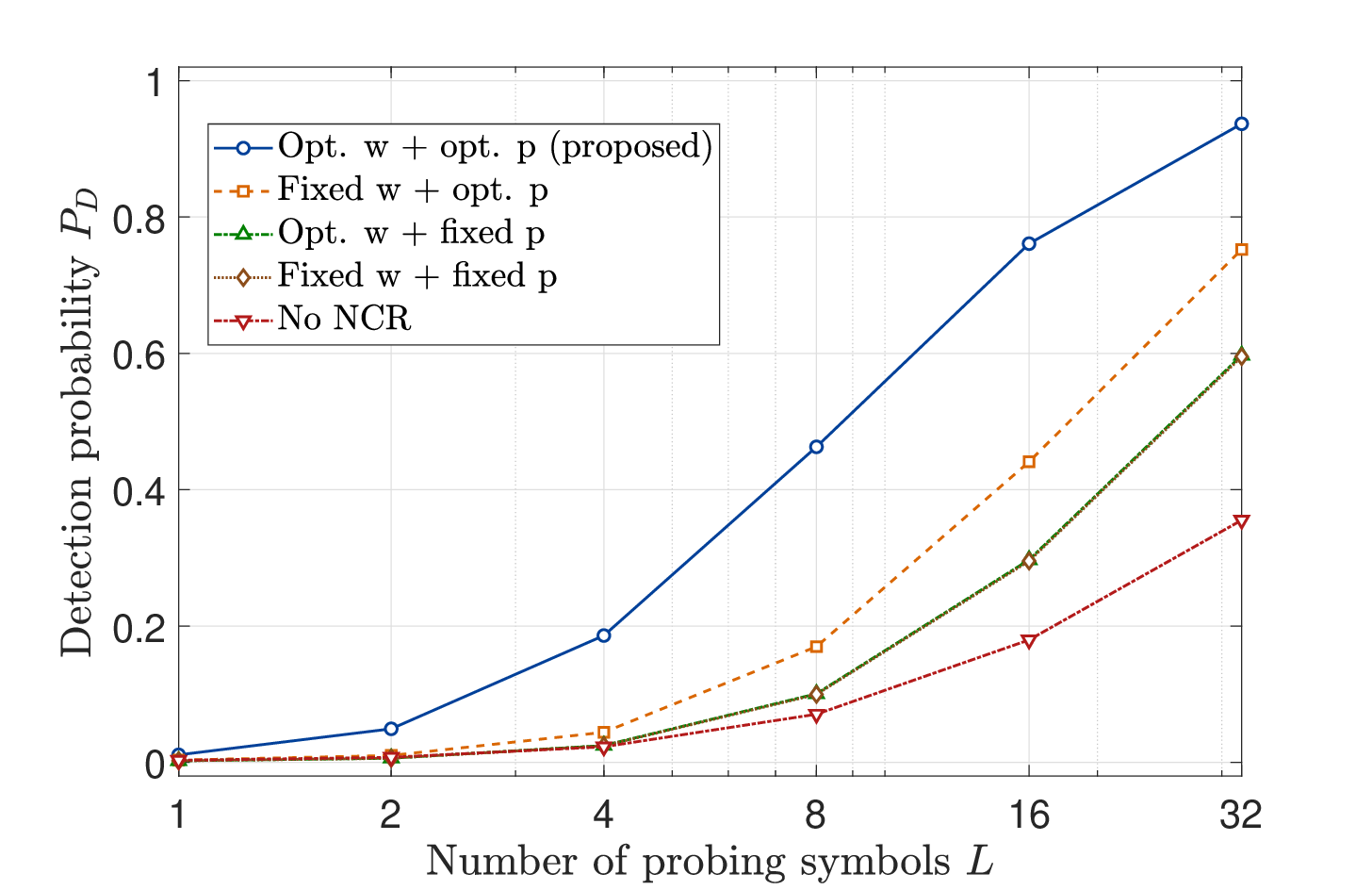}
\caption{Average detection probability of the ablation schemes versus the number of probing symbols for $\gamma=10$\,dB.}
\label{fig:L}
\end{figure}

In Fig.~\ref{fig:L}, we plot the average detection probability versus the number of probing symbols $L$ for $\gamma=10$\,dB. The proposed design achieves $P_{\mathrm{D}}=0.46$ and $0.76$ with $L=8$ and $L=16$, which are higher than the $0.44$ and $0.75$ of the fixed beamformer with $L=16$ and $L=32$, respectively. Hence, the joint design halves the sensing time that is required for a given detection performance. With $L=32$, the proposed design reaches $P_{\mathrm{D}}=0.94$, while the fixed power schemes and the scheme without NCRs reach only $0.60$ and $0.36$, respectively.

\section{Conclusions}

In this paper, we have considered uplink ISAC with a swarm of NCRs, modeled each incident and scattered path by an independent reflection coefficient, and utilized the GLRT detector, which does not require the statistics of the reflection coefficients. Then, we have proposed an alternating optimization in normalized variables, which improves the sensing SNR monotonically. The simulation results show that the joint design increases the detection probability from $0.30$ to $0.76$ at a $10$\,dB uplink SINR target compared to UEs that transmit with full power, and that the power control and the beamformer optimization have to be designed jointly. In future work, one can consider the correlation between the reflection coefficients of nearby NCRs, wideband operation with range-Doppler processing at the BS, and the design of the NCR phases for the uplink.


\begin{thebibliography}{99}
\bibitem{Liu2022} F. Liu, Y. Cui, C. Masouros, J. Xu, T. X. Han, Y. C. Eldar, and S. Buzzi, ``Integrated sensing and communications: Toward dual-functional wireless networks for 6G and beyond,'' \emph{IEEE J. Sel. Areas Commun.}, vol. 40, no. 6, pp. 1728--1767, Jun. 2022.
\bibitem{He2023} Z. He, W. Xu, H. Shen, D. W. K. Ng, Y. C. Eldar, and X. You, ``Full-duplex communication for ISAC: Joint beamforming and power optimization,'' \emph{IEEE J. Sel. Areas Commun.}, vol. 41, no. 9, pp. 2920--2936, Sep. 2023.
\bibitem{Carvalho2026} F. I. G. Carvalho, R. V. de O. Paiva, T. F. Maciel, V. F. Monteiro, F. R. M. Lima, D. C. Moreira, D. A. Sousa, B. Makki, M. {\AA}str{\"o}m, and L. Bao, ``Network-controlled repeater: An introduction,'' \emph{IEEE Commun. Standards Mag.}, vol. 10, no. 1, pp. 186--193, Mar. 2026.
\bibitem{Willhammar2024} S. Willhammar, H. Iimori, J. Vieira, L. Sundstr{\"o}m, F. Tufvesson, and E. G. Larsson, ``Achieving distributed MIMO performance with repeater-assisted cellular massive MIMO,'' \emph{IEEE Communications Magazine,} vol. 63, no. 3, pp. 114-119, March 2025.
\bibitem{ozan} O. A. Topal, {\"O}. T. Demir, E. Bj\"ornson and C. Cavdar, ``Fair and energy-efficient activation control mechanisms for repeater-assisted massive MIMO,'' \emph{23rd International Symposium on Modeling and Optimization in Mobile, Ad Hoc, and Wireless Networks (WiOpt),} Linkoping, Sweden, 2025, pp. 1-7.
\bibitem{Bai2025} J. Bai, A. Chowdhury, A. Hansson, and E. G. Larsson, ``Repeater swarm-assisted cellular systems: Interaction stability and performance analysis,'' \emph{IEEE Trans. Wireless Commun.}, vol. 25, pp. 10018-10034, 2026.
\bibitem{Mohammadi2026} M. Mohammadi, D. Kudathanthirige, H. A. Suraweera, H. Q. Ngo, and M. Matthaiou, ``Repeater-assisted massive MIMO full-duplex communications,'' \emph{IEEE International Conference on Acoustics, Speech and Signal Processing (ICASSP)}, 2026.
\bibitem{Akesson2025} H. {\AA}kesson, D. P. M. Osorio, and E. G. Larsson, ``Impact of network-controlled repeaters in integrated sensing and communication systems,'' \emph{33rd European Signal Processing Conference (EUSIPCO)}, 2025.
\bibitem{Chowdhury2025} A. Chowdhury and E. G. Larsson, ``On the performance of dual-antenna repeater assisted bi-static MIMO ISAC,''  \emph{IEEE Wireless Communications Letters,}, vol. 15, pp. 2468-2472, 2026.
\bibitem{Osorio2026} D. P. M. Osorio, K. Ueda, A. Chowdhury, H. Iimori, Y. Hama, K. Ishibashi, and E. G. Larsson, ``Physical-layer aspects of repeater-assisted MIMO,'' arXiv:2609.29846, 2026.
%\bibitem{Song2025} X. Song, X. Qin, X. Yu, J. Xu, and D. W. K. Ng, ``Active-IRS-enabled target detection,'' \emph{IEEE Wireless Commun. Lett.}, vol. 14, no. 9, pp. 2763--2767, Sep. 2025.
%\bibitem{Behdad2024} Z. Behdad, \"O. T. Demir, K. W. Sung, E. Bj{\"o}rnson, and C. Cavdar, ``Multi-static target detection and power allocation for integrated sensing and communication in cell-free massive MIMO,'' arXiv:2305.12523, 2024.
%\bibitem{Rivetti2024} S. Rivetti, \"O. T. Demir, E. Bj{\"o}rnson, and M. Skoglund, ``Clutter-aware target detection for ISAC in a millimeter-wave cell-free massive MIMO system,'' arXiv:2411.08759, 2024.
\bibitem{Fishler2006} E. Fishler, A. Haimovich, R. S. Blum, L. J. Cimini, D. Chizhik, and R. A. Valenzuela, ``Spatial diversity in radars---Models and detection performance,'' \emph{IEEE Trans. Signal Process.}, vol. 54, no. 3, pp. 823--838, Mar. 2006.
\bibitem{Haimovich2008} A. M. Haimovich, R. S. Blum, and L. J. Cimini, ``MIMO radar with widely separated antennas,'' \emph{IEEE Signal Process. Mag.}, vol. 25, no. 1, pp. 116--129, Jan. 2008.
\bibitem{Kay1998} S. M. Kay, \emph{Fundamentals of Statistical Signal Processing, Volume II: Detection Theory}. Prentice Hall, 1998.
%\bibitem{Scharf1994} L. L. Scharf and B. Friedlander, ``Matched subspace detectors,'' \emph{IEEE Trans. Signal Process.}, vol. 42, no. 8, pp. 2146--2157, Aug. 1994.
\bibitem{Yates1995} R. D. Yates, ``A framework for uplink power control in cellular radio systems,'' \emph{IEEE J. Sel. Areas Commun.}, vol. 13, no. 7, pp. 1341--1347, Sep. 1995.
\bibitem{3GPP38901} 3GPP, ``Study on channel model for frequencies from 0.5 to 100 GHz,'' TR 38.901, v17.0.0, Apr. 2022.
\end{thebibliography}
\end{document}